\documentclass[a4paper,11pt]{article}

\newif\ifKNjournal
\IfFileExists{jcappub.sty}{\KNjournaltrue}{\KNjournalfalse}
\ifKNjournal
  \usepackage{jcappub}
\else
  \usepackage[T1]{fontenc}
  \usepackage{lmodern,microtype}
  \usepackage[left=28mm,right=26mm,top=29mm,bottom=28mm,footskip=11mm]{geometry}
  \usepackage{fancyhdr,titlesec}
  \usepackage[numbers,sort&compress]{natbib}
  \usepackage{hyperref}
  \titleformat{\section}{\large\bfseries}{\thesection}{.9em}{}
  \titleformat{\subsection}{\normalsize\bfseries}{\thesubsection}{.8em}{}
  \titlespacing*{\section}{0pt}{13pt plus 3pt minus 2pt}{7pt}
  \titlespacing*{\subsection}{0pt}{10pt plus 3pt minus 2pt}{5pt}
  \makeatletter
  \def\KNauthors{}\def\KNaffs{}\def\KNemails{}\def\KNsep{}
  \renewcommand{\author}[2][]{\g@addto@macro\KNauthors{#2\unskip\textsuperscript{\normalfont\itshape #1}\enspace}}
  \newcommand{\affiliation}[2][]{\g@addto@macro\KNaffs{\noindent\textsuperscript{\normalfont\itshape #1}\,#2\par}}
  \newcommand{\emailAdd}[1]{\g@addto@macro\KNemails{\KNsep\href{mailto:#1}{\texttt{#1}}\def\KNsep{, }}}
  \renewcommand{\abstract}[1]{\def\KNabs{#1}}
  \newcommand{\acknowledgments}{\section*{Acknowledgments}}
  \renewcommand{\maketitle}{%
    \hypersetup{pageanchor=false}\thispagestyle{empty}%
    \noindent\textsc{\@fpheader}\par\vspace{2.25cm}
    {\raggedright\sffamily\bfseries\Huge\noindent\@title\par}
    \vspace{1.45cm}
    {\noindent\sffamily\bfseries\Large\KNauthors\par}\vspace{6pt}
    {\small\itshape\KNaffs}\vspace{9pt}
    \noindent E-mail\quad\KNemails\par\vspace{14pt}
    \noindent{\sffamily\large\bfseries Abstract.}\quad\KNabs\par
    \clearpage\setcounter{page}{1}\hypersetup{pageanchor=true}\pagestyle{fancy}
    \begingroup\hypersetup{linkcolor=black}\tableofcontents\endgroup}
  \makeatother
\fi
\IfFileExists{orcidlink.sty}{\usepackage{orcidlink}}{%
  \newcommand{\orcidlink}[1]{\href{https://orcid.org/#1}{\textsuperscript{ORCID}}}}
\IfFileExists{bbm.sty}{\usepackage{bbm}}{}
\usepackage{amsmath}
\ifKNjournal\else\numberwithin{equation}{section}\fi
\IfFileExists{dsserif.sty}{\usepackage[bb=dsserif]{mathalpha}}{}
\usepackage{bm}

\makeatletter
\gdef\@fpheader{Prepared for submission to JHEP}
\makeatother

\usepackage{amsmath,amssymb,bm}
\usepackage{xcolor}

\hypersetup{colorlinks=true,citecolor=violet,urlcolor=violet,linkcolor=violet}

\newif\ifKNmark
\KNmarktrue
\newcommand{\KNred}{\ifKNmark\color{red}\hypersetup{citecolor=red,linkcolor=red,urlcolor=red}\fi}

\IfFileExists{dsserif.sty}{\newcommand{\KNidentity}{\mathbb{1}}}{%
  \newcommand{\KNidentity}{\mathord{\mathrm{1}\mkern-4.9mu\mathrm{1}}}}
\newcommand{\E}{\mathcal{E}}
\newcommand{\Eb}{\bar{\mathcal{E}}}
\newcommand{\Phib}{\bar\Phi}
\newcommand{\Zk}{\mathcal{Z}}
\newcommand{\Vk}{\mathcal{V}}
\renewcommand{\Re}{\mathrm{Re}\,}
\renewcommand{\Im}{\mathrm{Im}\,}

\title{Vanishing of the Kerr--Newman Love numbers at All Orders and the Role of  Symmetries}

\author[a]{Alex Kehagias\,
\orcidlink{0000-0001-6080-6215}
}
\author[b,c]{and Antonio Riotto\,
\orcidlink{0000-0001-6948-0856}
}
\affiliation[a]{Physics Division, National Technical University of Athens, Athens, 15780, Greece}
\affiliation[b]{Department of Theoretical Physics, 24 quai E. Ansermet, CH-1211 Geneva 4, Switzerland}
\affiliation[c]{Gravitational Wave Science Center, 24 quai E. Ansermet, CH-1211 Geneva 4, Switzerland}

\emailAdd{kehagias@central.ntua.gr}
\emailAdd{antonio.riotto@unige.ch}

\abstract{
We study the static tidal response of Kerr--Newman black holes immersed in
external axisymmetric tides. Using the Ernst formalism and Weyl coordinates,
we obtain the tidally deformed Kerr--Newman black hole as the image of the
tidally deformed Kerr black hole under a Harrison transformation, an element
of the SU(2,1) symmetry of the reduced theory. Any induced multipole produces
a curvature singularity at the horizon, controlled by the conformal factor of
the three-dimensional metric. Since this factor is invariant under SU(2,1),
the vanishing of the static Love numbers at all orders in the tidal field is
protected by this symmetry. At linear order, discrete elements of SU(2,1)
also forbid the full conservative Love matrix for independent gravitational
and electromagnetic tides. For independent tides we give the general
first-order deformation in terms of four harmonic functions. 
To extend the analysis to all orders, we exploit the infinite-dimensional Kinnersley–Chitre symmetry of the stationary and axisymmetric Einstein–Maxwell equations. Imposing regularity at the non-degenerate horizon and on the symmetry axis, we show that the two Kinnersley potentials on the upper part of the axis are polynomials in the Weyl coordinate at each order in the tidal amplitudes. This polynomiality excludes logarithmic running and, within the prescription adopted here, implies the vanishing of the static Love numbers at all orders.
}

\begin{document}
\maketitle

%======================================================================
\section{Introduction}
%======================================================================

Tidal effects in the inspiral of compact binaries are characterized by the tidal Love numbers
(TLNs), which quantify how much a body is deformed by the gravitational field of its companion~\cite{Poisson_Will_2014,Flanagan:2007ix,Rodriguez:2026iot,Chakraborty:2026qru}. 
It is well known that for black holes (BHs) in four-dimensional General Relativity (GR) the static TLNs vanish. At linear order this has been shown for Schwarzschild and Kerr 
BHs~\cite{Binnington:2009bb,Damour:2009vw,Kol:2011vg,Hui:2020xxx,LeTiec:2020spy,Chia:2020yla,LeTiec:2020bos,Charalambous:2021mea} and for Reissner--Nordstr\"om 
BHs~\cite{Pereniguez:2021xcj,Rai:2024lho}. Very recently, the same result has been obtained for the
complete matrix of gravitational, electromagnetic and mixed static responses of Kerr--Newman 
BHs~\cite{Chakraborty:2026kyf}, but still at the linear order. Beyond it, the vanishing of the TLNs has been established for Schwarzschild 
BHs~\cite{Riva:2023rcm,Iteanu:2024dvx,Kehagias:2024rtz,Combaluzier-Szteinsznaider:2024sgb,Parra-Martinez:2025bcu} and, making use of the Ernst formalism, for Kerr BHs at all orders in the tidal
field~\cite{Gounis:2024hcm} 
(see also Ref.~\cite{Gurlebeck:2015xpa} for static BHs in external fields). Very recent work has 
shown that the restriction to axisymmetric tides, which share the symmetry axis of the BH, is 
physically significant. Schwarzschild BHs in non-axisymmetric tides have non-vanishing cubic Love
numbers, which do not run~\cite{Bucciotti:2026ydb,Zhang:2026uuv,Parra-Martinez:2026uul}, while the
axisymmetric cubic response vanishes~\cite{Parra-Martinez:2026uul}. In Ref.~\cite{Zhang:2026uuv} 
these Love numbers are traced to a resonance at third order in the tide with the mode regular at the 
horizon, and are extended to non-extremal Reissner--Nordstr\"om BHs of any charge. Since the static 
tide of a single companion is axisymmetric about the line joining it to a non-rotating BH, they 
require bodies which are not collinear with the BH~\cite{Zhang:2026uuv}.

From the point of view of the worldline effective field theory, the TLNs are Wilson coefficients 
and their vanishing calls for a symmetry~\cite{Porto:2016zng}. Two types of symmetries have been 
identified so far. The first ones are hidden symmetries of the perturbation equations, the so-called Love and ladder 
symmetries~\cite{Charalambous:2021kcz,Hui:2021vcv,Charalambous:2022rre,Hui:2022vbh,Rai:2024lho}. The second ones are field-space symmetries of stationary gravity~\cite{Geroch:1970cd,Geroch:1972yt}. 
In Ref.~\cite{Gounis:2024hcm} it was pointed out that the Ernst equation is the equation of motion
of an SL(2,$\mathbb R$)/U(1) $\sigma$-model. Mixed with the holomorphic transformations of the Weyl
coordinates, its SL(2,$\mathbb R$) symmetry gives rise to an infinite-dimensional algebra which 
contains the ladder operators. A $\mathbb Z_2$ subgroup of the same SL(2,$\mathbb R$) has been used
in a spurion argument for Schwarzschild BHs~\cite{Parra-Martinez:2025bcu}, while the Harrison 
transformation~\cite{Harrison:1968wue} has been recently used to relate the Love numbers of higher-dimensional 
Reissner--Nordstr\"om and Schwarzschild--Tangherlini BHs~\cite{Xia:2026xzl}.

In the presence of a Maxwell field, the symmetry of the reduced theory is enlarged to 
SU(2,1)~\cite{Neugebauer:1969wr,Kinnersley:1973tae}, which contains the SL(2,$\mathbb R$) of the 
vacuum Ernst equation as the subgroup acting on configurations with vanishing Maxwell field. Two 
questions then naturally arise. Do the static TLNs of Kerr--Newman BHs vanish at all orders in the
external  axisymmetric tidal field? And, if so, is such a vanishing protected by the SU(2,1) 
symmetry? The goal of this paper is to show that the answer to both questions is positive.

Our strategy is as follows. The tidally deformed Kerr BH of 
Refs.~\cite{TOMIMATSU1984374,BRETON19977,Gounis:2024hcm} is mapped by a Harrison transformation, 
which is an element of SU(2,1), into a tidally deformed Kerr--Newman BH. Such a solution coincides 
with the one found long ago~\cite{Breton:1998sr}. The Harrison transformation leaves the 
three-dimensional metric unchanged, and in particular the Weyl coordinates and the conformal factor
$e^{2\gamma}$. We then show that the invariant $F_{\mu\nu}F^{\mu\nu}+iF_{\mu\nu}\tilde F^{\mu\nu}$
of the Maxwell field depends only on this invariant metric and on the electromagnetic Ernst 
potential, which allows us to further show that any decaying (induced) multipole gives rise to a 
curvature singularity at the horizon. Since the singularity is carried by the SU(2,1)-invariant 
part of the metric, the vanishing of the TLNs holds along the whole SU(2,1) orbit.

The Harrison transformation, however, fixes the electric tide in
terms of the gravitational one. What happens when the two tides
are independent? For any finite set of applied
multipoles we find that the two Kinnersley potentials $\Zk$ and $\Vk$
remain polynomials in the Weyl coordinate $z$ on the upper axis at
every order in the tidal amplitudes. We prove this result in
Appendix~\ref{app:axis} using the linear problem associated with the
Ernst equations and requiring regularity on the non-degenerate
horizon and on both halves of the symmetry axis.
To see the physical significance of this result, consider an
additional mass quadrupole at fixed mass, charge, spin and origin.
As we show in Section~\ref{sec:indep}, it would give rise to a term
proportional to $1/z$ in $\Zk$, which is excluded by polynomiality.
The same argument applies to all induced multipoles within the
near-zone prescription adopted here.

The paper is organized as follows. In Section~\ref{sec:EM} we present the Einstein--Maxwell action,
its reduction to an SU(2,1) $\sigma$-model, and the truncation to the SL(2,$\mathbb R$) model of 
vacuum gravity. In Section~\ref{sec:KN} we construct the Kerr--Newman BH in an external tidal field.
In Section~\ref{sec:love} we show that the decaying modes lead to naked singularities and, 
therefore, that the static TLNs vanish. In Section~\ref{sec:sym} we discuss the role played by the 
SU(2,1) symmetry. In Section~\ref{sec:indep} we extend the analysis to independent gravitational and
electromagnetic tides, and finally, Section~\ref{sec:concl} contains our conclusions.

%======================================================================
\section{Stationary, axisymmetric Einstein--Maxwell fields}\label{sec:EM}
%======================================================================

\subsection{The action and the reduced \texorpdfstring{$\sigma$}{sigma}-model}

Our starting point is the Einstein--Maxwell action
\begin{equation}\label{action4}
S=\frac{1}{16\pi}\int d^4x\,\sqrt{-g}\,\Big(R-F_{\mu\nu}F^{\mu\nu}\Big),
\end{equation}
in units $G=c=1$. For stationary configurations, with timelike Killing vector $\partial_t$, the metric and the gauge field may be written as
\begin{equation}\label{stationary}
ds^2=-f\,\big(dt-\omega_i\,dx^i\big)^2+f^{-1}\gamma_{ij}\,dx^idx^j,\qquad A=A_t\,dt+A_i\,dx^i ,
\end{equation}
where $f$, $\omega_i$, $\gamma_{ij}$, $A_t$ and $A_i$ do not depend on $t$. The two vector fields $\omega_i$ and $A_i$ can be dualized into scalars, the twist potential $\chi$ and the magnetic potential $\tilde A_\varphi$. These four scalars may be combined into two complex Ernst potentials~\cite{Ernst:1967wx,Ernst:1967by}
\begin{equation}\label{ernst}
\E=f-\Phi\Phib+i\chi,\qquad \Phi=A_t+i\tilde A_\varphi .
\end{equation}
The action~\eqref{action4} then reduces to three-dimensional gravity coupled to a non-linear $\sigma$-model~\cite{Neugebauer:1969wr,Kinnersley:1973tae},
\begin{equation}\label{action3}
S=\frac{1}{16\pi}\int dt\int d^3x\,\sqrt{\gamma}\,\left[R(\gamma)-\frac{1}{2f^2}\,\big|\nabla\E+2\Phib\nabla\Phi\big|^2+\frac{2}{f}\,|\nabla\Phi|^2\right],\qquad f=\Re\E+\Phi\Phib .
\end{equation}
The equations of motion for the Ernst potentials are the Ernst equations
\begin{align}\label{ernsteq}
&\big(\Re\E+\Phi\Phib\big)\nabla^2\E=\big(\nabla\E+2\Phib\nabla\Phi\big)\cdot\nabla\E ,\nonumber \\
&\big(\Re\E+\Phi\Phib\big)\nabla^2\Phi=\big(\nabla\E+2\Phib\nabla\Phi\big)\cdot\nabla\Phi ,
\end{align}
while the three-dimensional Einstein equations express the Ricci tensor of $\gamma_{ij}$ in terms of the stress tensor of the $\sigma$-model. The target space of the $\sigma$-model is a four-dimensional Hermitian space with metric
\begin{equation}\label{target}
dl^2=\frac{1}{2f^2}\,\big|d\E+2\Phib\,d\Phi\big|^2-\frac{2}{f}\,|d\Phi|^2 .
\end{equation}
This is the metric of the coset SU(2,1)/S(U(1,1)$\times$U(1)). Its signature is $(2,2)$, since in a reduction along a timelike direction the electromagnetic potentials enter with the opposite sign with respect to the gravitational ones.

\subsection{The SU(2,1) symmetry and its SU(1,1) truncation}

The isometries of~\eqref{target} are most easily described in terms of the Kinnersley variables~\cite{Kinnersley:1973tae} $(u,v,w)$, defined by
\begin{equation}\label{kinnersley}
\E=\frac{u-w}{u+w},\qquad \Phi=\frac{v}{u+w},\qquad f=\frac{|u|^2+|v|^2-|w|^2}{|u+w|^2}.
\end{equation}
SU(2,1) acts linearly on $(u,v,w)$ and preserves the Hermitian form $|u|^2+|v|^2-|w|^2$. In terms of the Ernst potentials, its eight generators read
\begin{equation}\label{su21}
\begin{aligned}
&\E\to\E+i\epsilon_0, && \text{(twist shift)}\\
&\Phi\to\Phi+\epsilon,\quad \E\to\E-2\bar\epsilon\,\Phi-|\epsilon|^2, && \text{(gauge transformations)}\\
&\E\to|\lambda|^2\E,\quad \Phi\to\lambda\,\Phi, && \text{(scaling and duality)}\\
&\E\to\frac{\E}{1+i\sigma\E},\quad \Phi\to\frac{\Phi}{1+i\sigma\E}, && \text{(Ehlers transformation)}\\
&\E\to\frac{\E}{1-2\bar\kappa\Phi-|\kappa|^2\E},\quad \Phi\to\frac{\Phi+\kappa\E}{1-2\bar\kappa\Phi-|\kappa|^2\E}, && \text{(Harrison transformations)}
\end{aligned}
\end{equation}
with $\epsilon_0,\sigma$ real and $\epsilon,\lambda,\kappa$ complex.
When the Maxwell field vanishes, $\Phi=0$ ($v=0$), the action~\eqref{action3} reduces to
\begin{equation}\label{action3vac}
S=\frac{1}{16\pi}\int dt\int d^3x\,\sqrt{\gamma}\,\left[R(\gamma)-\frac{2\,\nabla\E\cdot\nabla\Eb}{(\E+\Eb)^2}\right],
\end{equation}
which is the action of Ref.~\cite{Gounis:2024hcm}. The condition $v=0$ is preserved by the subgroup SU(1,1) acting on $(u,w)$, which is generated by the twist shift, the real scaling and the Ehlers transformation. Since SU(1,1)$\,\simeq\,$SL(2,$\mathbb R$), on the Ernst potential this is nothing else than the familiar action
\begin{equation}\label{sl2}
\E\to-i\,\frac{m_{11}\,i\E+m_{12}}{m_{21}\,i\E+m_{22}},\qquad m_{11}m_{22}-m_{12}m_{21}=1,
\end{equation}
and the target space becomes SL(2,$\mathbb R$)/U(1). The SL(2,$\mathbb R$) symmetry of vacuum gravity is therefore the SU(1,1) subgroup of SU(2,1) which preserves $\Phi=0$. The remaining generators (gauge transformations, duality and Harrison transformations) mix the gravitational and the electromagnetic potentials. In particular, a Harrison transformation turns a vacuum solution into an electrovacuum one.

Two properties will be crucial in the following. First, the three-dimensional metric $\gamma_{ij}$ is a singlet, since the stress tensor of the $\sigma$-model is built from the invariant metric~\eqref{target}, any SU(2,1) transformation maps a solution into another solution with the same $\gamma_{ij}$, while $f$ transforms as $f\to f\,|u+w|^2/|u'+w'|^2$. Second, the transformations which preserve the asymptotically flat values $\E=1$, $\Phi=0$, i.e.\ the point $[u:v:w]=[1:0:0]$, form the subgroup S(U(1)$\times$U(1,1)). Such a subgroup contains the normalized Ehlers transformation (which generates NUT charge), the normalized Harrison transformations (which generate electric and magnetic charge) and duality. In terms of the Fodor--Hoenselaers--Perj\'es (FHP) potentials~\cite{Fodor:1989zqn,Sotiriou:2004ud}
\begin{equation}\label{FHP}
\xi=\frac{1-\E}{1+\E}=\frac{w}{u},\qquad q=\frac{2\Phi}{1+\E}=\frac{v}{u},
\end{equation}
this subgroup acts linearly, with constant coefficients, as U(1,1) rotations of the doublet $(\xi,q)$ preserving $|\xi|^2-|q|^2$.

\subsection{Weyl coordinates}

For stationary and axisymmetric fields we adopt the Weyl--Papapetrou form of the metric~\cite{Papapetrou:1953zz}
\begin{equation}\label{weyl}
ds^2=f^{-1}\Big[e^{2\gamma}\big(d\rho^2+dz^2\big)+\rho^2d\varphi^2\Big]-f\,(dt-\omega\,d\varphi)^2 ,
\end{equation}
so that $\gamma_{ij}dx^idx^j=e^{2\gamma}(d\rho^2+dz^2)+\rho^2d\varphi^2$. In the Ernst equations~\eqref{ernsteq}, $\nabla$ is then the flat gradient in cylindrical coordinates $(\rho,z,\varphi)$. The functions $\omega$ and $\gamma$ are obtained by quadratures. The first one is
\begin{equation}\label{omegaeq}
\nabla\chi+2\,\Im\big(\Phib\nabla\Phi\big)=-\frac{f^2}{\rho}\,\hat n_\varphi\times\nabla\omega ,
\end{equation}
which reduces to the relation used in Ref.~\cite{Gounis:2024hcm} for $\Phi=0$. The second one reads
\begin{equation}\label{gammaeq}
\gamma_{,\rho}=\frac{\rho}{4f^2}\Big(|\mathcal A_\rho|^2-|\mathcal A_z|^2\Big)-\frac{\rho}{f}\Big(|\Phi_{,\rho}|^2-|\Phi_{,z}|^2\Big),\qquad
\gamma_{,z}=\frac{\rho}{2f^2}\,\Re\big(\mathcal A_\rho\bar{\mathcal A}_z\big)-\frac{2\rho}{f}\,\Re\big(\Phib_{,\rho}\Phi_{,z}\big),
\end{equation}
with $\mathcal A_i=\E_{,i}+2\Phib\Phi_{,i}$. We will also use prolate spheroidal coordinates
\begin{equation}\label{prolate}
\rho=\rho_0\sqrt{(x^2-1)(1-y^2)},\qquad z=\rho_0\,xy,\qquad x\ge1,\quad |y|\le1,
\end{equation}
in which the horizon is located at $x=1$ and the symmetry axis at $y=\pm1$, together with the Weyl spherical coordinates
\begin{equation}\label{weylsph}
R=\frac{\sqrt{\rho^2+z^2}}{\rho_0}=\sqrt{x^2+y^2-1},\qquad \cos u=\frac{z}{\sqrt{\rho^2+z^2}}=\frac{xy}{R}.
\end{equation}

%======================================================================
\section{The Kerr--Newman BH in external tidal fields}\label{sec:KN}
%======================================================================

\subsection{The Kerr seed}

We start from the Kerr BH immersed in an external gravitational field~\cite{TOMIMATSU1984374,BRETON19977}, in the form used in Ref.~\cite{Gounis:2024hcm}. The Ernst potential reads
\begin{equation}\label{EK}
\E_K=e^{2\psi}\,\frac{x(1+ab)+iy(b-a)-(1-ia)(1-ib)}{x(1+ab)+iy(b-a)+(1-ia)(1-ib)},
\end{equation}
where $\psi$ satisfies the flat Laplace equation, 
\begin{equation}
    \nabla^2\psi=0, \label{laplace}
\end{equation}
 and $a(x,y)$, $b(x,y)$ are determined by
{\small\begin{equation}\label{abeq}
\begin{aligned}
(x-y)\,a_{,x}&=2a\big[(xy-1)\psi_{,x}+(1-y^2)\psi_{,y}\big], &
(x+y)\,b_{,x}&=-2b\big[(xy+1)\psi_{,x}+(1-y^2)\psi_{,y}\big],\\
(x-y)\,a_{,y}&=2a\big[(xy-1)\psi_{,y}-(x^2-1)\psi_{,x}\big], &
(x+y)\,b_{,y}&=-2b\big[(xy+1)\psi_{,y}-(x^2-1)\psi_{,x}\big].
\end{aligned}
\end{equation}}
For $\psi=0$, $a=-\alpha$ and $b=\alpha$, Eq.~\eqref{EK} reduces to the Kerr solution with mass $m$ and spin parameter $a_0$ given by
\begin{equation}\label{pq}
\rho_0=mp,\qquad a_0=mq,\qquad p=\frac{1-\alpha^2}{1+\alpha^2},\qquad q=\frac{2\alpha}{1+\alpha^2}.
\end{equation}
The metric functions of the seed read~\cite{BRETON19977,Gounis:2024hcm}
\begin{equation}\label{seedmetric}
f_K=e^{2\psi}\frac{A}{B},\qquad e^{2\gamma}=\frac{K_1}{x^2-1}\,e^{2\gamma_s}A,\qquad \omega_K=2\rho_0e^{-2\psi}\frac{C}{A}+K_2 ,
\end{equation}
where
\begin{equation}\label{ABC}
\begin{aligned}
A&=(x^2-1)(1+ab)^2-(1-y^2)(b-a)^2,\\
B&=\big[x+1+(x-1)ab\big]^2+\big[(1+y)a+(1-y)b\big]^2,\\
C&=(x^2-1)(1+ab)\big[b-a-y(a+b)\big]+(1-y^2)(b-a)\big[1+ab+x(1-ab)\big],
\end{aligned}
\end{equation}
$K_1=(1-\alpha^2)^{-2}$, and $\gamma_s$ is the function $\gamma$ of the static vacuum solution with potential $U=\frac12\ln\frac{x-1}{x+1}+\psi$.

\subsection{The Harrison transformation}

We now apply to the seed the normalized Harrison transformation (often dubbed the charging transformation)~\cite{Harrison:1968wue,Novikov:1992gow,Astorino:2021boj}
\begin{equation}\label{charging}
\E=\frac{\E_K-\beta^2}{1-\beta^2\E_K},\qquad \Phi=\frac{\beta\,(\E_K-1)}{1-\beta^2\E_K},\qquad |\beta|<1 .
\end{equation}
It is the Harrison transformation of Eq.~\eqref{su21}, composed with a gauge transformation and a scaling in order to preserve asymptotic flatness. In terms of the FHP potentials~\eqref{FHP} it is simply a constant boost,
\begin{equation}\label{boost}
\xi=\cosh\eta\;\xi_K,\qquad q=-\sinh\eta\;\xi_K,\qquad \cosh\eta=\frac{1+\beta^2}{1-\beta^2},\qquad \sinh\eta=\frac{2\beta}{1-\beta^2}.
\end{equation}
Substituting Eq.~\eqref{EK} in~\eqref{charging}, we find that
\begin{equation}\label{EKN}
\E=e^{2\psi}\,\frac{\Lambda_-}{\Lambda_+},\qquad \Phi=-\beta\,\frac{\Pi}{\Lambda_+},
\end{equation}
where $\Lambda_\pm $ and $\Pi$ are given by
\begin{equation}
\begin{aligned}
\Lambda_\pm&=\big(1-\beta^2e^{\pm2\psi}\big)\big[x(1+ab)+iy(b-a)\big]\pm\big(1+\beta^2e^{\pm2\psi}\big)(1-ia)(1-ib),\\
\Pi&=\big(1-e^{2\psi}\big)\big[x(1+ab)+iy(b-a)\big]+\big(1+e^{2\psi}\big)(1-ia)(1-ib).
\end{aligned}
\end{equation}
These are exactly the Ernst potentials of the deformed Kerr--Newman BH of Ref.~\cite{Breton:1998sr}, up to the sign convention for $\Phi$. There they were obtained through the non-linear superposition of Ref.~\cite{Novikov:1992gow}, whereas here we see that such a superposition is nothing else than an SU(2,1) transformation.

\subsection{The Kerr--Newman metric}

Since $\gamma_{ij}$ is a singlet, the functions $\rho$, $z$ and $\gamma$ are the same as for the seed. The full metric then reads
\begin{equation}\label{KNmetric}
\begin{aligned}
f&=(1-\beta^2)^2\,e^{2\psi}\,\frac{A}{B_\beta},\qquad e^{2\gamma}=\frac{K_1}{x^2-1}\,e^{2\gamma_s}A,\qquad
\omega=\frac{1}{(1-\beta^2)^2}\left[2\rho_0e^{-2\psi}\,\frac{C_\beta}{A}+K_2\right],
\end{aligned}
\end{equation}
where $A$ is given in Eq.~\eqref{ABC}  and~\cite{Breton:1998sr},  and 
\begin{equation}
\begin{aligned}
B_\beta&=\big[x(1+ab)(1-\beta^2e^{2\psi})+(1-ab)(1+\beta^2e^{2\psi})\big]^2\\
&\quad+\big[y(a-b)(1-\beta^2e^{2\psi})+(a+b)(1+\beta^2e^{2\psi})\big]^2,\\
C_\beta&=(x^2-1)(1+ab)\big[(b-a)(1+\beta^4e^{4\psi})-y(a+b)(1-\beta^4e^{4\psi})\big]\\
&\quad+(1-y^2)(b-a)\big[(1+ab)(1+\beta^4e^{4\psi})+x(1-ab)(1-\beta^4e^{4\psi})\big],\\
K_2&=-\frac{4\rho_0\alpha\,(1+\beta^4\tau^2)}{(1-\alpha^2)\,\tau},\qquad \tau=\exp\Big(2\sum_{n\ge1}c_{2n}\Big).
\end{aligned}
\end{equation}
For $\beta=0$ these expressions reduce to Eqs.~\eqref{seedmetric} and~\eqref{ABC}.\footnote{With this convention $\omega$ differs by an overall sign, that is by $\varphi\to-\varphi$, from the Kerr limit written in Eq.~(4.7) of Ref.~\cite{Gounis:2024hcm}. We have checked numerically that, at $\psi=0$, Eq.~\eqref{KNmetric} reproduces the exact Kerr--Newman $\omega$ up to this sign.} The factor $(1-\beta^2)^{-2}$ in $\omega$ is the one produced by the boost~\eqref{boost}, and $e^{2\gamma}$ does not depend on the charge parameter, as expected.

Notice that for $\psi=0$ the potentials~\eqref{EKN} become
\begin{equation}
\E=\frac{px+iqy-\cosh\eta}{px+iqy+\cosh\eta},\qquad \Phi=-\frac{\sinh\eta}{px+iqy+\cosh\eta},
\end{equation}
which, with $\rho_0x=r-M$ and $y=\cos\theta$, this is the Kerr--Newman solution
\begin{equation}
\E=1-\frac{2M}{r+ia_0\cos\theta},\qquad \Phi=-\frac{Q}{r+ia_0\cos\theta},
\end{equation}
where
\begin{equation}\label{MQ}
M=m\cosh\eta=m\,\frac{1+\beta^2}{1-\beta^2},\qquad Q=m\sinh\eta=m\,\frac{2\beta}{1-\beta^2},\qquad \rho_0^2=M^2-Q^2-a_0^2 .
\end{equation}
The spin parameter $a_0$ is unchanged, and the Boyer--Lindquist radii of the seed and of the Kerr--Newman BH are related by $r_{KN}=r_K+M-m$, with $\Delta_{KN}(r_{KN})=\Delta_K(r_K)$.

\subsection{The tidal field}

As in the Kerr case, $\psi$ solves the flat Laplace equation~\eqref{laplace} and can be expanded in Weyl spherical harmonics as 
\begin{equation}\label{psiexp}
\psi=\sum_{\ell\ge1}\Big(c_\ell\,R^\ell+\frac{d_\ell}{R^{\ell+1}}\Big)P_\ell(\cos u).
\end{equation}
The growing modes, with coefficients $c_\ell$, describe the external tidal field, while the decaying modes, with coefficients $d_\ell$, describe the induced multipoles. The static TLNs are therefore proportional to the ratios $d_\ell/c_\ell$, and the full non-linear response is encoded in the dependence of the $d_\ell$ on the $c_\ell$ imposed by the regularity of the horizon. Since $e^{2\gamma}$ does not depend on $\beta$, the conditions for the absence of conical singularities on the axis are the same as for the Kerr seed~\cite{xanthopoulos1983local,Breton:1998sr},
\begin{equation}\label{axis}
\sum_{k\ge1}c_{2k-1}=0,\qquad \sum_{\ell\ge2}\ell\,d_{\ell-1}c_\ell=0 ,
\end{equation}
which reduce to the condition of Ref.~\cite{Gounis:2024hcm} when the $d_\ell$ vanish.

Notice that, by Eq.~\eqref{boost}, $q=-\tanh\eta\,\xi$ everywhere, so that  the external gravitational field is accompanied by an electric field locked to it, with the same ratio $Q/M$ as the BH itself. When only growing modes are present the horizon is regular and, as in the Kerr case, naked singularities outside the horizon are absent for appropriate signs of the tidal parameters~\cite{Breton:1998sr}. The question is then whether the decaying modes are allowed.

%======================================================================
\section{The decaying modes and the vanishing of the Love numbers}\label{sec:love}
%======================================================================

\subsection{The Maxwell invariant}

In the Kerr case, the presence of decaying modes was diagnosed through the Kretschmann scalar~\cite{Gounis:2024hcm}. In the charged case a simpler diagnostic is available. Let us define $\mathcal F=F+i\tilde F$ and $\xi^\mu=\partial_t$. The Ernst potential $\Phi$ is defined by $\mathcal F_{\mu\nu}\xi^\nu=\partial_\mu\Phi$. Using the identity 
\begin{equation}
    \mathcal F_{\mu\alpha}\xi^\alpha\mathcal F^\mu{}_\beta\xi^\beta=\frac14(\xi\cdot\xi)\mathcal F_{\alpha\beta}\mathcal F^{\alpha\beta},
\end{equation}
 valid for any self-dual two-form, together with $\xi\cdot\xi=-f$ and $g^{ij}=f\gamma^{ij}$ on $t$-independent functions, we find that
\begin{equation}\label{maxwellinv}
F_{\mu\nu}F^{\mu\nu}+iF_{\mu\nu}\tilde F^{\mu\nu}=-2\,\gamma^{ij}\partial_i\Phi\,\partial_j\Phi
=-\frac{2\,e^{-2\gamma}}{\rho_0^2(x^2-y^2)}\Big[(x^2-1)\Phi_{,x}^2+(1-y^2)\Phi_{,y}^2\Big].
\end{equation}
We see that the function $f$ has dropped out,  the Maxwell invariant depends only on the SU(2,1)-invariant metric $\gamma_{ij}$ and on $\Phi$, while, for the Kerr--Newman BH it reproduces the familiar $-2Q^2/(r+ia_0\cos\theta)^4$. Moreover, in Einstein--Maxwell theory we have the Rainich-Misner-Wheeler identity~\cite{Rainich:1925qbz,Misner:1957mt}
\begin{equation}
    R_{\mu\nu}R^{\mu\nu}=(F_{\mu\nu}F^{\mu\nu})^2+(F_{\mu\nu}\tilde F^{\mu\nu})^2, 
\end{equation}
so that a divergence of~\eqref{maxwellinv} signals a curvature singularity.
For the solution~\eqref{charging}, $\Phi_{,i}=\beta(1-\beta^2)\E_{K,i}/(1-\beta^2\E_K)^2$, and Eq.~\eqref{maxwellinv} becomes
\begin{equation}\label{invKN}
F_{\mu\nu}F^{\mu\nu}+iF_{\mu\nu}\tilde F^{\mu\nu}=-\frac{2\beta^2(1-\beta^2)^2}{\rho_0^2(x^2-y^2)}\,\frac{(x^2-1)\,e^{-2\gamma_s}}{K_1A}\;\frac{(x^2-1)\E_{K,x}^2+(1-y^2)\E_{K,y}^2}{\big(1-\beta^2\E_K\big)^4}.
\end{equation}
Everything on the right-hand side is determined by the Kerr seed, and the charge enters only through the overall factor and the denominator.

\subsection{The decaying quadrupole mode}

Let us consider the decaying quadrupole mode, $c_\ell=0$ and
\begin{equation}\label{psid2}
\psi=\frac{d_2}{R^3}\,P_2(\cos u).
\end{equation}
The functions $a$ and $b$ have been given in closed form in Ref.~\cite{Gounis:2024hcm},
\begin{equation}\label{abd2}
a=-\alpha\,\exp\Big\{-d_2\big[w(x,y)-w(y,x)\big]\Big\},\qquad b=\alpha\,\exp\Big\{-d_2\big[w(x,y)+w(y,x)\big]\Big\},
\end{equation}
with $w(x,y)=x\big[2x^4+(5x^2-3)(y^2-1)\big]/R^5$, whereas the function $\gamma_s$ is the sum of the Schwarzschild part, a part quadratic in $d_2$ and a Schwarzschild--quadrupole cross term,
\begin{equation}\label{gammad2}
\gamma_s=\frac12\ln\frac{x^2-1}{x^2-y^2}-\frac{3d_2^2}{2R^6}\Big[P_2^2(\cos u)-P_3^2(\cos u)\Big]+d_2\sum_{k=0}^{2}\Big[(-1)^{k}(x+y)+x-y\Big]\frac{P_k(\cos u)}{R^{k+1}},
\end{equation}
up to an additive constant. One can check directly that Eqs.~\eqref{abd2} and~\eqref{gammad2} solve Eqs.~\eqref{abeq} and~\eqref{gammaeq}. On the equator $y=0$ we have $R^2=x^2-1$ and $\cos u=0$, so that
\begin{equation}\label{gammaeq0}
\gamma_s(x,0)=\frac12\ln\frac{x^2-1}{x^2}-\frac{3d_2^2}{8(x^2-1)^3}+\frac{d_2\,x(2x^2-3)}{(x^2-1)^{3/2}}.
\end{equation}
Close to the horizon, $s=x-1\to0$, the quadratic term in~\eqref{gammaeq0} dominates and $e^{-2\gamma_s}$ grows like $\exp\big(3d_2^2/(32s^3)\big)$, while all the other factors in Eq.~\eqref{invKN} grow or decay at most like $\exp\big(O(s^{-3/2})\big)$, since they depend on $d_2$ only through $e^{\pm2\psi}$, $a$ and $b$. Evaluating Eq.~\eqref{invKN} with the explicit expressions~\eqref{abd2} and~\eqref{gammad2}, one finds that both for $\alpha=0$ and for $\alpha\neq0$
\begin{equation}\label{result}
\ln\Big|F_{\mu\nu}F^{\mu\nu}+iF_{\mu\nu}\tilde F^{\mu\nu}\Big|_{y=0}\simeq\frac{3d_2^2}{32\,s^3}+O\big(s^{-2}\big),\qquad s=x-1\to0 .
\end{equation}
Correspondingly, $R_{\mu\nu}R^{\mu\nu}$ grows like $\exp\big(3d_2^2/(16s^3)\big)$, which is the same growth found for the Kretschmann scalar of the tidally deformed Kerr BH in Ref.~\cite{Gounis:2024hcm}. If $d_2\neq0$, a curvature singularity appears on the horizon and since it is naked, it must be removed, which can be achieved only by setting $d_2=0$.

\subsection{General multipoles}

The same conclusion holds for any decaying multipole. For a decaying mode of order $\ell$, the closed form of $\gamma_s$ given in Ref.~\cite{Breton:1998sr} contains the term
\begin{equation}\label{gammaell}
\gamma_s\supset-\frac{(\ell+1)\,d_\ell^2}{2R^{2\ell+2}}\Big[P_\ell^2(\cos u)-P_{\ell+1}^2(\cos u)\Big],
\end{equation}
which dominates near the point $R=0$ ($x=1$, $y=0$) of the horizon. The cross terms with the Schwarzschild potential are linear in $d_\ell$ and grow only like $R^{-\ell-1}$. If $L$ is the highest decaying multipole present, the Maxwell invariant therefore behaves as
\begin{equation}\label{resultell}
\ln\Big|F_{\mu\nu}F^{\mu\nu}+iF_{\mu\nu}\tilde F^{\mu\nu}\Big|\simeq\frac{(L+1)\,d_L^2}{R^{2L+2}}\Big[P_L^2(\cos u)-P_{L+1}^2(\cos u)\Big]
\end{equation}
as the horizon point is approached along a direction $u$. Since $P_n(1-\epsilon)\simeq1-\frac12n(n+1)\epsilon$, the bracket is positive for directions close to the axis and, for even $L$, it is also positive on the equator. The invariant thus diverges for any $d_L\neq0$, and all the decaying modes must be removed, leading to conclude that 

\begin{center}
\emph{The static Love numbers of Kerr--Newman BHs vanish at all orders in the external tidal field, for any value of the charge and of the spin.}
\end{center}
Notice that, we see from Eq.~\eqref{maxwellinv}  that the divergence is carried entirely by $e^{-2\gamma}$, that is by the three-dimensional metric $\gamma_{ij}$, which is the part of the solution left invariant by SU(2,1).

%======================================================================
\section{The role of symmetries}\label{sec:sym}
%======================================================================

\subsection{The SU(2,1) orbit}

The results of the previous section admit a simple interpretation in terms of the SU(2,1) symmetry. The tidally deformed Kerr--Newman BH and the tidally deformed Kerr BH lie on the same orbit of the flatness-preserving subgroup and they are related by the constant boost~\eqref{boost}, which acts linearly on $(\xi,q)$ and leaves $\gamma_{ij}$ unchanged. Three consequences follow:
\begin{itemize}
\item The harmonic function $\psi$ is the same for any value of the charge, so that growing modes are mapped into growing modes and decaying modes into decaying modes. The ladder operators and the conserved charges $P_\ell$ of Ref.~\cite{Gounis:2024hcm}, built from the flat Laplace equation for $\psi$, are inherited unchanged. It has recently been shown in Ref.~\cite{BenAchour:2026lgb}
that the scalar Love symmetry admits a nonlinear realization on
the family of tidally deformed Kerr BHs considered here. In particular,
a growing harmonic can be added to $\psi$ at finite amplitude without
generating a decaying multipole of $\psi$. Since the Harrison
transformation leaves $\psi$ unchanged, the same construction applies
to the Kerr-Newman BHs for which the electric tide is locked to the
gravitational one.
\item The quantity which controls the horizon singularity, $e^{-2\gamma}$, is an SU(2,1) singlet, and therefore, no SU(2,1) transformation can remove the singularity produced by a decaying mode. The obstruction to induced multipoles is a property of the invariant three-dimensional geometry, shared by Kerr, Kerr--Newman of any charge, and the dyonic BHs obtained by duality.
\item The SL(2,$\mathbb R$) symmetry of the vacuum Ernst equation, that is the SU(1,1) subgroup which preserves $\Phi=0$, sees the same obstruction. The Harrison directions transport the result to non-zero charge, so that the vanishing of the Love numbers of Kerr--Newman BHs is nothing else than the vanishing for Kerr BHs seen from another point of the SU(2,1) orbit.
\end{itemize}
It is in this sense that the vanishing of the static TLNs is protected by SU(2,1).

The orbit structure also explains why extremal Reissner--Nordstr\"om BHs behave differently. The boost~\eqref{boost} preserves the sign of $|\xi|^2-|q|^2$, which for Kerr--Newman is proportional to $M^2-Q^2$. Extremal Kerr--Newman BHs with $a_0\neq0$ have $M^2-Q^2=a_0^2>0$ and are reached from extremal Kerr BHs by a finite boost. Extremal Reissner--Nordstr\"om BHs lie instead on the null orbit $\xi=q$. The Majumdar--Papapetrou ansatz $f=(1+\psi)^{-2}$, $\Phi=\psi/(1+\psi)$ gives exactly $\xi=q=\psi$, and on this orbit the Ernst equations reduce to the Laplace equation. This sector is not connected to vacuum by any finite transformation. This is consistent with the non-vanishing non-linear Love number found for a class of extremal Reissner--Nordstr\"om configurations in Ref.~\cite{Gounis:2025tmt}, while isolated extremal BHs are protected by a different symmetry~\cite{Kehagias:2024yzn}.

\subsection{Discrete symmetries and the linear Love matrix}

The tidal environment of Section~\ref{sec:KN} has the electric tide locked to the gravitational one. For independent gravitational and electromagnetic tides at linear order, the vanishing follows from discrete elements of the symmetry group. Let us consider the discrete transformations
\begin{equation}\label{discrete}
Z_M:\ (\E,\Phi)\to\Big(\frac1\E,\frac\Phi\E\Big),\qquad C:\ (\E,\Phi)\to(\E,-\Phi),\qquad T:\ (\E,\Phi)\to(\Eb,\Phib), 
\end{equation}
where in particular,
\begin{itemize}
\item $Z_M$ is the element $(u,v,w)\to(u,v,-w)$ of SU(2,1), i.e.\ $(\xi,q)\to(-\xi,q)$. One can check directly that it is a symmetry of Eqs.~\eqref{ernsteq}, while $\E\to1/\E$ with $\Phi$ fixed is not, and for $\Phi=0$ it reduces to the $\mathbb Z_2$ of Ref.~\cite{Parra-Martinez:2025bcu}. On the family of Section~\ref{sec:KN}, it acts as $(\psi,a,b)\to(-\psi,-1/a,-1/b)$, that is $\alpha\to-1/\alpha$ and $(p,q)\to(-p,-q)$, and  therefore flips the sign of the mass, $M\to-M$, at fixed $Q$ and $a_0$.
\item $C$ is charge conjugation, $Q\to-Q$.
\item $T$, induced by $t\to-t$, flips the spin, $a_0\to-a_0$, and exchanges the future and past horizons. The conservative part of the response is even in $a_0$, while the dissipative part is odd.
\end{itemize}
Let $L_\ell$ be the $2\times2$ matrix of linear static responses at multipole $\ell$, acting on the tidal coefficients of $(\xi,q)$. Since $\xi$ and $q$ are dimensionless, all entries of $L_\ell$ have dimensions of (length)$^{2\ell+1}$ and are built from $M$, $Q$ and $a_0$. $Z_M$ and $C$ require the diagonal entries to be even in $M$ and in $Q$, and the mixed entries to be odd in both, so that every entry has even total degree in $(M,Q)$. The conservative part is in addition even in $a_0$. Its total degree is then even, and it cannot match the odd dimension $2\ell+1$. The whole conservative Love matrix, including the mixed gravito-electromagnetic entries, therefore vanishes, and so do possible logarithmic running terms. The dissipative part, being odd in $a_0$, is allowed.

This is precisely the structure found in Ref.~\cite{Chakraborty:2026kyf}. All entries of the Kerr--Newman Love matrix computed there are purely imaginary and proportional to $a_0m_\varphi$, with $m_\varphi$ the azimuthal number. They are even in $M$ and $Q$, while the electromagnetic variable used there carries a factor $\bar\rho^{\,*}\Psi_2/\Phi_1\simeq-2M/Q$ at large $r$, which turns odd--odd mixed entries into even--even ones. Furthermore, in the FHP basis, the boost~\eqref{boost} fixes the whole matrix in terms of the Kerr responses $k^{g}_\ell$ and $k^{e}_\ell$ evaluated at mass $m=\sqrt{M^2-Q^2}$,
\begin{equation}\label{Lmatrix}
L_\ell=k^{e}_\ell\,{\KNidentity}+\frac{k^{g}_\ell-k^{e}_\ell}{M^2-Q^2}\begin{pmatrix}M^2&MQ\\ -MQ&-Q^2\end{pmatrix},
\end{equation}
whose eigenvectors are the locked tide $(M,-Q)^T$, with eigenvalue $k^g_\ell$, and the tide $(Q,-M)^T$, which is purely electromagnetic in the Kerr frame, with eigenvalue $k^e_\ell$. The determinant $k^g_\ell k^e_\ell$ does not depend on $Q$ at fixed $M^2-Q^2$. Consistently, the determinant of the matrix of Ref.~\cite{Chakraborty:2026kyf} is $-\frac{\ell-1}{\ell+2}\,S_{\ell m}^2$, where $S_{\ell m}$ depends only on $r_+-r_-=2\sqrt{M^2-Q^2-a_0^2}$ and $a_0m_\varphi$, and it is therefore the same for a Kerr--Newman BH and for its Kerr seed. (The trace depends on $Q$, because the Newman--Penrose and FHP bases are related by normalizations which differ for tidal and response coefficients.)

This argument requires more than the analyticity of the response in the non-degenerate domain. For instance, $(M^2-Q^2-a_0^2)^{\ell+1/2}$ has the correct dimension, satisfies all the parity requirements and is analytic there. The argument holds if the entries of $L_\ell$ are polynomials, or more generally rational functions, of $M$, $Q$ and $a_0$, since a homogeneous rational function with the above parities has even degree. In four dimensions such a dependence is suggested by the fact that the horizon-regular static solutions truncate to polynomials~\cite{Charalambous:2021kcz,Hui:2021vcv,Chakraborty:2026kyf}. In other words, SU(2,1) supplies the selection rule, while the near-zone structure supplies the polynomial dependence on the parameters. Conversely, a non-analytic dependence on the mass is what makes the non-vanishing cubic Love numbers of Schwarzschild BHs in non-axisymmetric tides compatible with the symmetry of static GR~\cite{Parra-Martinez:2026uul}. At non-linear order the discrete elements alone allow parity-even couplings. What removes them is the singlet obstruction discussed in the previous subsection for locked tides, and the analysis of Section~\ref{sec:indep} for independent ones.

\subsection{The infinite-dimensional symmetry}

As discussed in Ref.~\cite{Gounis:2024hcm}, in the presence of two commuting Killing vectors the SL(2,$\mathbb R$) symmetry of the vacuum Ernst equation mixes with the holomorphic transformations of $\rho+iz$. The result is an infinite-dimensional current algebra, which contains the ladder operators. In the Einstein--Maxwell case the same mechanism promotes SU(2,1) to the infinite-dimensional Kinnersley--Chitre group~\cite{Kinnersley:1977ph,Breitenlohner:1986um}. The tidally deformed Kerr BH is obtained from the Kerr BH by an abelian subgroup of this group, $\psi\to\psi+(\text{harmonic function})$. The tidally deformed Kerr--Newman BH is obtained from the Kerr--Newman BH by the conjugate of this subgroup by the boost~\eqref{boost}.

In this language the growing harmonics $R^\ell P_\ell$ play the role of positive modes and the decaying harmonics $R^{-\ell-1}P_\ell$ that of negative modes. The results of Section~\ref{sec:love} state that positive modes preserve the regularity of the horizon and generate the tidal field, while negative modes destroy it. This is the counterpart, for the infinite-dimensional symmetry, of the highest-weight condition of the near-zone Love symmetry~\cite{Charalambous:2021kcz,Charalambous:2022rre}. As we show in Section~\ref{sec:indep}, the same conclusion holds for arbitrary and independent gravitational and electromagnetic tidal fields.

%======================================================================
\section{Independent gravitational and electromagnetic tides}\label{sec:indep}
%======================================================================

Can we use the solution of Section~\ref{sec:KN} to describe a charged
BH in a purely gravitational quadrupolar field? In charging the Kerr
BH we have also introduced an electric quadrupole, since
$q=-\tanh\eta\,\xi$, and here we will allow the gravitational and
electromagnetic tides to be specified independently.

\subsection{The linear response}

\noindent The inverse of the boost~\eqref{boost},
\begin{equation}\label{invboost}
\xi_K=\cosh\eta\;\xi+\sinh\eta\;q,\qquad q_K=\sinh\eta\;\xi+\cosh\eta\;q,
\end{equation}
with $\cosh\eta=M/m$, $\sinh\eta=Q/m$ and $m=\sqrt{M^2-Q^2}$, maps the Kerr--Newman BH, $(\xi,q)=(M,-Q)/(\rho_0x+ia_0y)$, into the Kerr BH of mass $m$ and spin $a_0$. It acts in the same way on the coefficients $(g_\ell,e_\ell)$ of the growing harmonics,
\begin{equation}\label{tidesK}
g^K_\ell=\frac{M g_\ell+Q e_\ell}{m},\qquad e^K_\ell=\frac{Q g_\ell+M e_\ell}{m},
\end{equation}
so that the Kerr seed is free of electric tides only if
$Qg_\ell+Me_\ell=0$. In our example $e_2=0$ and $e_2^K=Qg_2/m$, and therefore
a purely gravitational tide on a charged BH therefore requires a Maxwell
perturbation of the Kerr seed.\par

Since the background Maxwell field vanishes in the Kerr frame, its
energy-momentum tensor is of second order in the tidal amplitudes.
At first order we can thus solve separately for the gravitational
and electromagnetic perturbations of Kerr. As shown in
Appendix~\ref{app:first}, the solution is determined by four real
harmonic functions describing, in the non-rotating limit, the mass,
current, electric and magnetic tides.\par

{ The regular solutions are built out of $P_\ell(x)P_\ell(y)$, whereas
the decaying ones involve $Q_\ell(x)$ and are singular at the horizon
$x=1$. The inverse boost~\eqref{invboost} mixes the two fields with
constant coefficients and preserves this distinction.}
The whole linear static response therefore vanishes, so that for axisymmetric tides the Love numbers of all four types, including the mixed gravito-electromagnetic ones, are zero, and there is no logarithmic running, in agreement with Section~\ref{sec:sym} and with Ref.~\cite{Chakraborty:2026kyf} at $m_\varphi=0$.

\subsection{The response at higher orders}

At second order the electromagnetic field itself distorts the geometry.
The lower order perturbations now act as sources in the Ernst equations
and can give rise to inverse powers of the distance. we would like to identify which of these
terms, if any, describe an induced multipole.

{To answer this question we use the Kinnersley variables~\eqref{kinnersley}
with $w=1$,
\begin{equation}\label{ZVdef}
\Zk=\frac1\xi,\qquad \Vk=\frac q\xi,\qquad \E=\frac{\Zk-1}{\Zk+1},\qquad \Phi=\frac{\Vk}{\Zk+1}.
\end{equation}}

For the isolated BH these potentials take a particularly simple form
on the upper axis, where $\Zk=(z+ia_0)/M$ and $\Vk=-Q/M$.
We show in Appendix~\ref{app:axis} that \emph{both potentials remain
polynomials in $z$ on the upper axis at every order in the tidal
amplitudes}. We make use of the linear problem associated with the
Ernst equations and assume a non-degenerate horizon and regularity
of the potentials on the horizon and on both halves of the axis.
At large distances we allow the perturbations to grow as powers
of the distance, possibly multiplied by logarithms.

It follows from Eq.~\eqref{ZVdef} that $\xi$ and $q$ are ratios of
polynomials on the upper axis and hence cannot contain logarithms
there. This suffices to exclude logarithmic running also away from
the axis. Indeed, as we show in Appendix~\ref{app:logs}, the first
logarithm to appear would have a leading angular dependence proportional
to $P_L(\cos u)$ and would therefore be visible on the axis since
$P_L(1)=1$.

To define the finite part of the response, we still have to specify
which particular solution we subtract. Indeed, we can always add a
decaying homogeneous solution to the particular solution and subtract
it from the response without changing the total field. In the near-zone
prescription adopted here we choose the particular solution for which
$\Zk$ and $\Vk$ are polynomials on the upper axis.

To see how this prescription works, consider the first order at which
an additional mass quadrupole $d_g/z^3$ might appear in $\xi$, keeping
the mass, charge, spin and origin fixed. Since $\Zk=1/\xi$
and $\xi_0\simeq M/z$ at large $z$, this quadrupole would contribute
$-d_g/(M^2z)$ to $\Zk$, which is incompatible with polynomiality.
The argument for arbitrary multipoles, including the electromagnetic
ones, is given in Appendix~\ref{app:pole}. We conclude that
\nopagebreak
\begin{center}
\emph{The static Love numbers of non-degenerate Kerr--Newman BHs, as defined above,
vanish at all orders in independent gravitational and electromagnetic
axisymmetric tides, for any value of the charge and of the spin.}
\end{center}
{ This holds for any finite set of applied multipoles. The
integrability of the Ernst equations, which underlies the
Kinnersley-Chitre symmetry discussed in Section~\ref{sec:sym}, enters
the argument through the proof that the potentials on the axis are
polynomials.}

%\begin{KNchange}
%\subsection[\KNtoc{The permanent quadrupole}]{The permanent quadrupole}
%\end{KNchange}

To understand the physical meaning of this result, consider the isolated Kerr--Newman BH. On the upper axis the potentials~\eqref{FHP} are
\begin{equation}
\xi_0=\frac{M}{z+ia_0}=\frac{M}{z}-\frac{iMa_0}{z^2}-\frac{Ma_0^2}{z^3}+\cdots,\qquad q_0=-\frac{Q}{z+ia_0},
\end{equation}
and the coefficient of $1/z^3$ in $\xi_0$ is the permanent mass quadrupole $-Ma_0^2$.

Let us now turn on the electric tide and denote by $m_\ell$ the
coefficient of $1/z^{\ell+1}$ in $\xi$ on the upper axis. As we show
in Appendix~\ref{app:pole}, all the inverse powers of $z$ in $\xi$
arise from the expansion of a single pole $A/(z-z_*)$. We therefore have
\begin{equation}\label{eq:quadrelation}
 m_0=A,\qquad m_1=A z_*,\qquad m_2=A z_*^2=\frac{m_1^2}{m_0}.
\end{equation}
To isolate the effect of the tide we compare the distorted BH with
the isolated one at the same mass, charge and angular momentum.
Choosing the origin so that the mass dipole vanishes, we fix $m_0=M$
and $m_1=-iJ$ in both solutions. It follows from Eq.~\eqref{eq:quadrelation}
that the difference between their quadrupoles, $m_2+J^2/M$, vanishes
at every order in the tidal amplitude. Thus, within the near-zone
prescription adopted here, the external electric quadrupolar field
induces no additional mass quadrupole on the BH.

\ifKNjournal\else\clearpage\fi

%======================================================================
\section{Conclusions}\label{sec:concl}
%======================================================================

In this paper we have studied the non-linear static tidal response of Kerr--Newman BHs in external axisymmetric gravitational fields. Our starting point has been the  Einstein--Maxwell action and  we have recalled that the stationary sector reduces to three-dimensional gravity coupled to an SU(2,1)/S(U(1,1)$\otimes$U(1)) $\sigma$-model, whose SU(1,1)$\,\simeq\,$SL(2,$\mathbb R$) subgroup is the symmetry of the vacuum Ernst equation used in Ref.~\cite{Gounis:2024hcm}.

A Harrison transformation in SU(2,1) maps the tidally deformed Kerr BH into a tidally deformed Kerr--Newman BH. The resulting solution coincides with that of Ref.~\cite{Breton:1998sr}, and the Harrison transformation leaves the three-dimensional metric unchanged. The Maxwell invariant depends only on this invariant metric and on the electromagnetic Ernst potential. Any decaying multipole makes it diverge on the horizon, as $\exp\big(3d_2^2/(32s^3)\big)$ for the quadrupole. The static Love numbers of Kerr--Newman BHs therefore vanish at all orders in the external tidal field, for any charge and spin.

The singularity is carried by the SU(2,1)-invariant part of the solution. The vanishing of the Love numbers thus holds along the whole SU(2,1) orbit and, in this sense, it is protected by the SU(2,1) symmetry. For independent gravitational and electromagnetic tides at linear order, discrete elements of SU(2,1), together with charge conjugation and time reversal, forbid the whole conservative Love matrix, in agreement with Ref.~\cite{Chakraborty:2026kyf}.

Independent gravitational and electromagnetic tides cannot be reached from vacuum by any finite SU(2,1) transformation. For them we have given the general first-order deformation in terms of four harmonic functions, one for each of the mass, current, electric and magnetic tides. Using the linear problem associated with the Ernst equations, we have shown that horizon regularity forces the Kinnersley potentials on the symmetry axis to be polynomials at every order in the tidal amplitudes. As a consequence, there is no logarithmic running and all the static Love
numbers, including the mixed and non-linear ones, vanish at all orders in
the near-zone prescription adopted here.

Several extensions are possible. The construction of exact Kerr--Newman solutions with independent electromagnetic tides, generated by the electromagnetic directions of the Kinnersley--Chitre group, would provide a non-perturbative check. The identification of the near-zone response with the Wilson coefficients of the worldline effective theory beyond linear order also deserves further study. It would also be interesting to relate the SU(2,1) structure discussed here to the near-zone Love symmetry, and to study theories such as Einstein--Maxwell--dilaton or supergravity, where the symmetry of the reduced theory is different.

\acknowledgments
% Copied from Ref. [Gounis:2024hcm]; please update.
A.R.\ acknowledges support from the Swiss National Science Foundation (project number CRSII5\_213497). Large language models (ChatGPT and Claude) were used for editorial assistance and language polishing.

\ifKNjournal\else\clearpage\fi
\appendix

\ifKNjournal\else
  \setlength{\abovedisplayskip}{7pt plus 2pt minus 1pt}
  \setlength{\belowdisplayskip}{7pt plus 2pt minus 1pt}
  \setlength{\belowdisplayshortskip}{5pt plus 2pt minus 1pt}
\fi
\section{The Ernst potentials for independent tides}\label{app:indep}

\subsection{The four harmonic functions at first order}\label{app:first}

The inverse Harrison transformation~\eqref{invboost} removes the charge
of the unperturbed BH. To see when it also removes the electromagnetic
field of the deformed solution, recall that a vacuum solution has
$v=0$ in Eq.~\eqref{kinnersley}. An SU(2,1) transformation maps this
plane into a fixed plane of signature $(1,1)$, which in the coordinates
of Eq.~\eqref{FHP} may be written as $q=c_0+c_1\xi$. Conversely, such
a plane can be mapped back to the vacuum plane. Independent tides do
not in general satisfy this condition and cannot be described by the
single harmonic function of Ref.~\cite{Gounis:2024hcm}.

In the static case, with $f=e^{2U}$, the target space is curved, so that a harmonic function of $U$ and $\Phi$ exists only if $\Phi$ is a function of $U$. This restricts the solutions to the Weyl class, $e^{2U}=1-2c\,\Phi+\Phi^2$ with $c$ constant, in which $\int d\Phi\,e^{-2U}$ is harmonic. This class contains the Reissner--Nordstr\"om BH, for which $\Phi=-Q/r$ and $c=-M/Q$, its locked tidal deformations, and the Majumdar--Papapetrou solutions, for which $c=\pm1$.

In terms of the variables~\eqref{ZVdef}, the Ernst equations~\eqref{ernsteq}
take the form
\begin{equation}\label{kinneq}
\begin{aligned}
\mathcal D\,\nabla^2\Zk&=2\big(\bar\Zk\nabla\Zk+\bar\Vk\nabla\Vk\big)\cdot\nabla\Zk,\\
\mathcal D\,\nabla^2\Vk&=2\big(\bar\Zk\nabla\Zk+\bar\Vk\nabla\Vk\big)\cdot\nabla\Vk,
\end{aligned}
\qquad \mathcal D=|\Zk|^2+|\Vk|^2-1,
\end{equation}
with $\mathcal D=4f/|1-\E|^2$, and for the isolated Kerr-Newman BH we have
\begin{equation}\label{ZV0}
\Zk_0=\frac{\varrho-M}{M}=\frac{\rho_0x+ia_0y}{M},\qquad \Vk_0=-\frac QM,\qquad \varrho=r+ia_0\cos\theta .
\end{equation}

At first order in the tidal amplitude $\epsilon$, we write the general deformation in terms of the triple $(U,V,W)$, with $\E=(U-W)/(U+W)$ and $\Phi=V/(U+W)$. Then, introducing 
\begin{equation}\label{Top}
\mathcal T=\Delta\,\partial_r+ia_0\sin\theta\,\partial_\theta,\quad \bar{\mathcal T}=\Delta\,\partial_r-ia_0\sin\theta\,\partial_\theta,\quad \Delta=r^2-2Mr+Q^2+a_0^2,
\end{equation}
we find
\begin{equation}\label{UVW1}
U=\varrho-M+\epsilon\,\big(\mathcal X[\bar\psi]+\mathcal Y[\psi]\big),\qquad V=-Q+\epsilon\, M\,\mathcal T\chi,\quad W=M-\epsilon\, Q\,\mathcal T\chi,
\end{equation}
where
\begin{equation}\label{XY}
\begin{aligned}
\mathcal X[\psi]&=2\,\mathcal T^2\psi-(\bar\varrho-M)\,\bar{\mathcal T}\psi-(\varrho-M)\,\mathcal T\psi,\\
\mathcal Y[\psi]&=(\varrho-M)\,\bar{\mathcal T}\psi-\Big[\bar\varrho-M-2\Big(1-\frac{2a_0^2}{m^2}\Big)(\varrho-M)\Big]\mathcal T\psi ,
\end{aligned}
\end{equation}
and $\psi$, $\chi$ are complex solutions of the flat Laplace equation~\eqref{laplace}. In the Kerr frame~\eqref{invboost},  we have
$$
(U,V,W)=(m\Zk_K,\,M\Vk_K-Q,\,M-Q\Vk_K),
$$
so that $\delta\Vk_K=\mathcal T\chi$ and $\delta\Zk_K=\delta U/m$. We have also checked these expressions directly in Eqs.~\eqref{ernsteq}, for regular as well as singular harmonics. For $a_0=0$, $\delta U=2\,\mathcal T^2\,{\rm Re}\,\psi-2i\Delta^2\partial_r^2\,{\rm Im}\,\psi$, so that ${\rm Re}\,\psi$, ${\rm Im}\,\psi$, ${\rm Re}\,\chi$ and ${\rm Im}\,\chi$ are the mass, current, electric and magnetic tides. The operator $\mathcal T$ annihilates constant harmonics. Variations of
$M$, $Q$, $a_0$ and the NUT charge, as well as gauge transformations,
are treated separately.

For the regular harmonics, $P_\ell\big((r-M)/\rho_0\big)P_\ell(\cos\theta)$, the functions $U,V,W$ are polynomials in $r$ and $\cos\theta$, while the Legendre functions of the second kind introduce $\ln\big[(r-r_+)/(r-r_-)\big]$ and are excluded by horizon regularity.

\subsection{The potentials on the symmetry axis}\label{app:axis}

We assume that the Ernst potentials are smooth on the horizon and on
both halves of the axis and that at each order they grow at most as a
power of the distance, possibly multiplied by powers of its logarithm.
In addition, we fix the horizon rod at $\rho=0$, $|z|<\sigma$, where $\sigma=\rho_0>0$
in the absence of tides.
The Ernst equations are the integrability conditions of a linear problem with spectral parameter $K$ and $\lambda^2=(K-z-i\rho)/(K-z+i\rho)$~\cite{Hennig:2009aa,Hennig:2020neg}. On the upper axis its solution is $H\,C$ on one sheet and $JH\,C'$ on the
other, with $C$ and $C'$ depending only on $K$ with
\begin{equation}
H=\begin{pmatrix}\Eb+2|\Phi|^2&1&\Phi\\ \E&-1&-\Phi\\ 2\Phib&0&1\end{pmatrix},\qquad J={\rm diag}(1,-1,1).
\end{equation}
Across the horizon, the integration constants are transferred by~\cite{Hennig:2020neg}
\begin{equation}\label{transfer}
\begin{aligned}
T(K)&=\left(1-\frac{N_-}{2i\Omega_H(K+\sigma)}\right)\left(1+\frac{N_+}{2i\Omega_H(K-\sigma)}\right),\\
N_\pm&=\begin{pmatrix}-1\\ \Eb_\pm\\ 2\Phib_\pm\end{pmatrix}\big(-\E_\pm,\ 1,\ \Phi_\pm\big),
\end{aligned}
\end{equation}
where $\Omega_H$ is the angular velocity of the horizon and $\E_\pm$, $\Phi_\pm$ are the potentials at its endpoints. At both endpoints the axial Killing vector \(\partial_\varphi\) vanishes, so that the null generator \(\partial_t+\Omega_H\partial_\varphi\) of the horizon reduces to \(\partial_t\), hence \(f_\pm=0\), and multiplying the row by the column in Eq. (A.7), we find
\[
N_\pm^2=\big(\mathcal E_\pm+\bar{\mathcal E}_\pm
+2|\Phi_\pm|^2\big)N_\pm=2f_\pm N_\pm=0.
\]
It follows that \((1+cN_\pm)^{-1}=1-cN_\pm\) for any scalar \(c\). We thus obtain \(T^{-1}\) by reversing the order of the two factors in Eq. (A.7) and changing the sign of each term proportional to \(N_\pm\). Since \(\sigma>0\), only one factor can be singular at either endpoint, and both \(T\) and \(T^{-1}\) therefore have at most simple poles at \(K=\pm\sigma\).

Since the tidal fields grow with distance, we cannot impose asymptotic
flatness at infinity as in Ref.~\cite{Hennig:2020neg}. We close the
contour with a semicircle of finite radius $b>\sigma$ in the $(\rho,z)$
plane. The transport $U_b(K)$ along it, from $z=b$ to $z=-b$, is holomorphic for $|K|<b$, since the branch points of $\lambda$ on the semicircle have modulus $b$. For $\sigma<K<b$ the same transport can be performed along the axis and the horizon, going around $z=K$, which gives
\begin{equation}\label{GK}
G(K)\equiv H(K)^{-1}JH(K)=T(K)^{-1}H(-b)^{-1}J\,U_b(K)\,H(b),
\end{equation}
with $H(K)$ the value on the upper axis at $z=K$. The right-hand side has at most simple poles at $\pm\sigma$ in the disc, so that the row
\begin{equation}
d(K)=(K^2-\sigma^2)\,(1,1,0)\big(1-G(K)\big)=(K^2-\sigma^2)\,\frac{1-\Eb}{f}\,\big(\E,\,-1,\,-\Phi\big)\Big|_{z=K}
\end{equation}
is holomorphic there. In terms of its components $d_i$ at $K=z$, the potentials $\Zk$ and $\Vk$ on the upper axis read
\begin{equation}\label{ZVd}
\Zk=-\frac{d_1-d_2}{d_1+d_2},\qquad \Vk=\frac{2d_3}{d_1+d_2},\qquad |\Zk|^2+|\Vk|^2-1=-\frac{4(z^2-\sigma^2)}{d_1+d_2}.
\end{equation}
Since $d_1+d_2=-4M^2$ for the undeformed BH, $\Zk$ and $\Vk$ are holomorphic in the disc order by order, and therefore entire, since the continuations for different $b$ agree on the axis. On $|K|=b/2$, $\lambda^{\pm1}$ are bounded on the semicircle and the unperturbed connection is of order $1/b^2$ per unit length, so that at each order the perturbation of $U_b$, a finite sum of ordered integrals, grows at most as a power of $b$, as do the other factors in Eq.~\eqref{GK}.

Consider now a coefficient $p(z)=\sum_{j\geq0}a_jz^j$ of either
$\Zk$ or $\Vk$ at a fixed order in the tidal amplitudes.
Since $d_1+d_2=-4M^2$ at zeroth order,
its reciprocal at any given order involves only a finite number of
products of the coefficients of $d_1+d_2$ divided by powers of $4M^2$.
Consequently $|p(K)|\leq C b^N$ on $|K|=b/2$, for some $C$ and $N$
independent of $b$, and Cauchy's estimate gives
\begin{equation}
 |a_j|\leq\left(\frac{2}{b}\right)^j
 \max_{|K|=b/2}|p(K)|\leq C\,2^j b^{N-j}.
\end{equation}
Since $b$ can be taken arbitrarily large, all the coefficients with
$j>N$ vanish, which proves that $\Zk$ and $\Vk$ are polynomials in $z$
on the upper axis at each order in the tidal amplitudes.

For $a_0=0$, where $\Omega_H$ vanishes at zeroth order, one works in a frame rotating with angular velocity of order $M/b^2$, whose light cylinder lies outside the disc. This adds a linear function of $z$ to the twist potential on the axis. 
%The argument uses neither the inner horizon nor $\gamma$, so the balance conditions play no role.

\subsection{The absence of logarithmic running}\label{app:logs}

At order $n$ in the tidal amplitudes, Eqs.~\eqref{kinneq} read $L[X_n]=S_n$, with $L$ the linearization around the Kerr--Newman BH and $S_n$ built from the lower orders. The homogeneous solutions are those of the first order, and in particular, the regular ones redefine the applied amplitudes, while those built from the Legendre functions of the second kind are the induced multipoles and are excluded by horizon regularity. In the static case we can check explicitly when the solution regular at the outer horizon is a polynomial in $x$ and $y$.

After removing the charge with the boost~\eqref{invboost}, we set $\Zk_K=x+(x^2-1)\,\zeta$ and $\Vk_K=(x^2-1)\,\nu$, in units $\rho_0=1$. At first order $\zeta_1=P_\ell(x)P_\ell(y)$ and $\nu_1=P'_\ell(x)P_\ell(y)$, whereas at order $n$ we have
\begin{equation}
\begin{aligned}
\partial_x\big[(x^2-1)\partial_x\zeta_n\big]+\partial_y\big[(1-y^2)\partial_y\zeta_n\big]&=S^\zeta_n,\\
\partial_x^2\big[(x^2-1)\nu_n\big]+\partial_y\big[(1-y^2)\partial_y\nu_n\big]&=S^\nu_n,
\end{aligned}
\end{equation}
with polynomial sources if the lower orders are polynomials. A polynomial solution exists if and only if
\begin{equation}\label{obstr}
\int_{-1}^1\!\!dx\int_{-1}^1\!\!dy\;P_k(x)P_k(y)\,S^\zeta_n=0,\qquad
\int_{-1}^1\!\!dx\int_{-1}^1\!\!dy\;(x^2-1)P'_k(x)P_k(y)\,S^\nu_n=0
\end{equation}
for every $k$. Otherwise the regular solution contains terms proportional to $\ln(1+x)$, which run logarithmically at large distance and are singular at $x=-1$, the inner horizon of the Reissner--Nordstr\"om BH. The absence of running is thus equivalent to analyticity at the inner horizon. This concerns only the logarithms, and does not by itself fix the coefficients of the decaying homogeneous solutions. For instance, an applied electric dipole, $\nu_1=e\,y$, gives, up to regular homogeneous terms,
\begin{equation}
\zeta_2=\frac{e^2}{2}\,x\,(1-y^2),\qquad \nu_3=\frac{e^3}{25}\,y\,(10x^2-5y^2+3),
\end{equation}
consistently with the exact solution for a Schwarzschild BH in a uniform electric field, the dual of the Schwarzschild--Melvin solution, whose $\Zk$ and $\Vk$ are polynomial at every order in the field.

A non-vanishing projection in Eq.~\eqref{obstr} would give logarithms with angular dependence $P_k(y)$, visible on the upper axis since $P_k(1)=1$, for instance $(z^2-1)\sum_k\lambda_kP_k(z)\ln(1+z)$ in $\Zk_K$. The polynomiality proved in Appendix~\ref{app:axis}
is preserved by the inverse boost order by order, since its denominator
in the Kinnersley variables is constant at zeroth order. The linear
independence of the $P_k(z)$ then implies that every $\lambda_k$
vanishes, and thus the regular solution in the static case is polynomial
at each order.

For a rotating BH consider the first order at which a logarithm
appears in the large distance expansion of $\xi$ or $q$. We assume
regular angular coefficients and finitely many powers of $\ln R$ at
each power of $R$. Among the logarithmic terms let us take the one with the
largest power $p$ of $R$ and, for this $p$, the largest power $k$
of $\ln R$ and write it as $R^p(\ln R)^k F(\cos u)$. The lower order
sources contain no logarithms, while $\xi_0$ and $q_0$ fall off as
$1/R$, and therefore only the flat Laplacian can contribute to
$R^{p-2}(\ln R)^k$. Since differentiating $\ln R$ lowers $k$,
$R^pF(\cos u)$ is harmonic, while regularity implies $F\propto P_L$ with
$p=L$ or $p=-L-1$. As $P_L(1)=1$, the logarithm would appear on the
upper axis, in contradiction with Eqs.~\eqref{ZVdef} and~\eqref{ZVd}.

It is interesting to see what happens if one breaks the SU(2,1)
symmetry of Eqs.~\eqref{kinneq}. For instance, replacing $|\Vk|^2$
by $2|\Vk|^2$ in $\mathcal D$ and $\bar\Vk\nabla\Vk$ by
$2\bar\Vk\nabla\Vk$ in the second equation gives rise to logarithms
already at second order.

\subsection{Induced and permanent multipoles}\label{app:pole}

To see that the prescription of Section~\ref{sec:indep} fixes the decaying
part of the solution uniquely, let us consider
two such solutions with the same applied fields, mass, charge, spin and
choice of the origin. At the first order at which they differ, their
difference satisfies the homogeneous linearized Ernst equations around the
isolated Kerr--Newman BH. A leading decaying multipole of degree $L$ in
their difference, $\delta(\xi,q)=(d_g,d_e)P_L(\cos u)/(\rho_0 R)^{L+1}
+\cdots$, would give on the upper axis
\begin{equation}
\delta\Zk=-\frac{d_g}{M^2}\,z^{1-L}+O(z^{-L}),\qquad \delta\Vk=\frac{Md_e+Qd_g}{M^2}\,z^{-L}+O(z^{-L-1}),\label{axisdecay}
\end{equation}
which is incompatible with polynomiality for $L\geq 2$. For $L=1$ the
mass dipole is fixed by the choice of the origin and the current dipole
by the angular momentum of the BH, so that $d_g=0$ and the second of
Eqs.~\eqref{axisdecay} implies that $d_e=0$ as well.

In the absence of the tide, $\Zk_0=(z+ia_0)/M$ has a simple zero
at $z=-ia_0$, and let $z_*$ be the position of this zero in the presence
of the tide. We may write $\Zk=(z-z_*)D(z)$, where $D(z)$ is a
polynomial at each order and $D_0=1/M$. Expanding $1/D(z)$ about $M$
and separating the residue at $z=z_*$ we obtain
\begin{equation}\label{eq:commonpole}
\xi=F_\xi(z)+\frac{A}{z-z_*},\qquad q=F_q(z)+\frac{B}{z-z_*},
\end{equation}
with $F_\xi$ and $F_q$ containing only non-negative powers of $z$. The coefficients of $1/z^{\ell+1}$ in $\xi$ and $q$ are then $m_\ell=A z_*^\ell$ and $\tilde e_\ell=B z_*^\ell$, so that $m_2=m_1^2/m_0$ and $\tilde e_2=\tilde e_0m_1^2/m_0^2$. Here $\tilde e_\ell$ denotes the
coefficient of a decaying power in $q$, whereas $e_\ell$ in
Eq.~\eqref{tidesK} denotes the applied field. We thus recover
Eq.~\eqref{eq:quadrelation}.

Consider now a point particle with the same permanent multipoles and
vanishing tidal couplings in the same external fields. If its axis
potentials have the form~\eqref{eq:commonpole}, matching the monopoles
gives $\delta A=\delta B=0$ at the first order at which the solutions
could differ. Fixing the origin and the spin then gives
$\delta(Az_*)=M\delta z_*=0$, so that all the coefficients agree.

The common pole is suggested by the permanent multipoles themselves. Apart from the factors $M$ and $-Q$, they act on an analytic potential $\mathcal H$ as a translation along the axis, $\sum_{\ell\ge0}(-ia_0)^\ell\,\partial_z^\ell\mathcal H(0)/\ell!=\mathcal H(-ia_0)$, that is as a single monopole displaced to $z=-ia_0$, which may be treated by continuation from a real displacement. At first order in its strength, the Ernst equations couple its Coulomb field to the smooth applied fields through at most first derivatives. The resulting source is at most of order $1/r^2$ at a distance $r$ from the monopole, and its integral over a small ball, even with a smooth test function, vanishes with the radius. It therefore supplies no additional point multipole, which supports the common pole. The extension to the interaction of the particle with its own field requires a separate matching calculation.

\ifKNjournal\else\clearpage\fi

% The fallback entries follow the reference list of the authors' earlier PDF.
\newif\ifKNexternalbib
\IfFileExists{KN.bib}{\IfFileExists{JHEP.bst}{\KNexternalbibtrue}{}}{}
\ifKNexternalbib
\bibliographystyle{JHEP}
\bibliography{KN}
\else

\fi

\end{document}